\documentclass[journal=jacsat,manuscript=article]{achemso}

\usepackage[version=3]{mhchem} 
\usepackage{chemformula}
\usepackage{booktabs}
\usepackage{gensymb}
\usepackage{amssymb}
\usepackage{mciteplus}

\author{Oscar Gonzalez}
\affiliation{Department of Chemistry, University of California, Berkeley, CA, USA}
\alsoaffiliation{Materials Science Division, Lawrence Berkeley National Laboratory, Berkeley, CA, USA}
\author{Ariana Ray}
\affiliation
{Department of Chemistry, University of California, Berkeley, CA, USA}
\author{Shannon S. Fender}
\affiliation{Department of Chemistry, University of California, Berkeley, CA, USA}
\author{David W. Sherer}
\affiliation{Department of Chemistry, University of California, Berkeley, CA, USA}
\author{D. Kwabena Bediako}
\email{bediako@berkeley.edu}
\affiliation{Department of Chemistry, University of California, Berkeley, CA, USA}
\alsoaffiliation
{Chemical Sciences Division, Lawrence Berkeley National Laboratory, Berkeley, CA, USA}
\altaffiliation{Kavli Energy NanoSciences Institute, Berkeley, CA, USA}

\title[An \textsf{achemso} demo]
  {Intrinsic exchange bias from incoherent intercalant registry in a non-coplanar antiferromagnet}

\begin{document}

\begin{tocentry}

\includegraphics{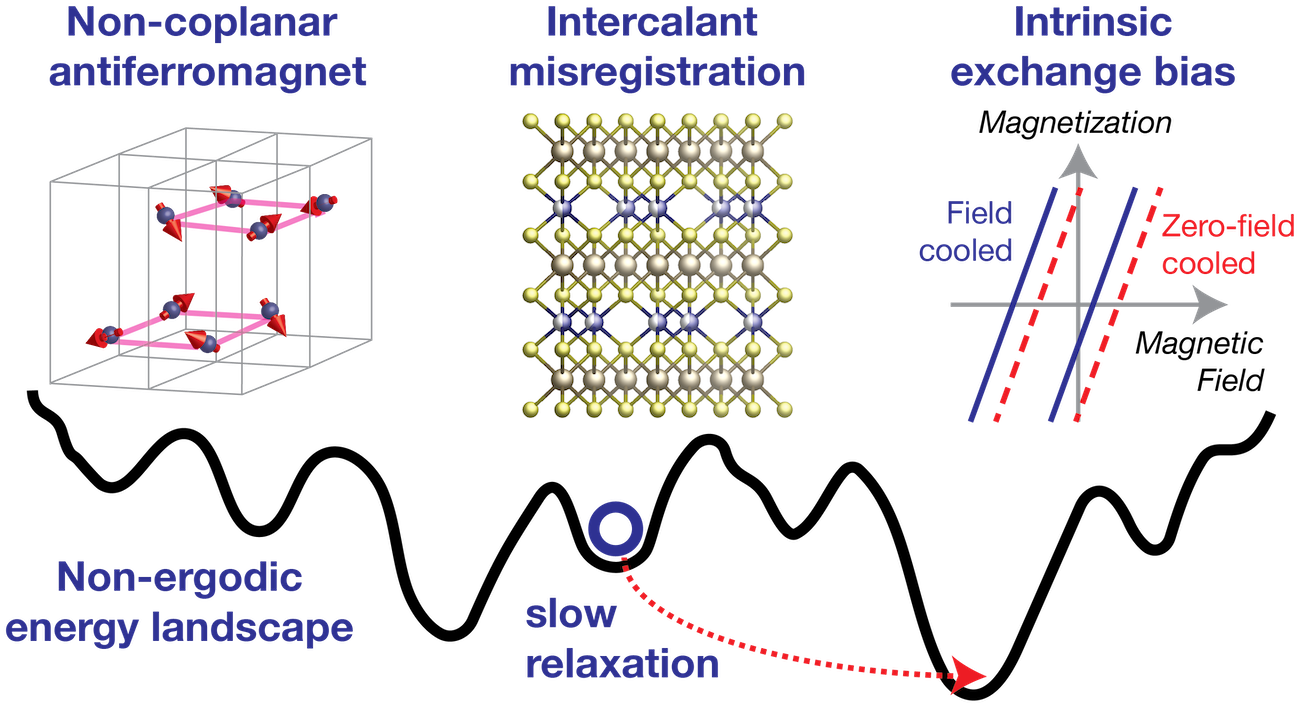}





\end{tocentry}

\begin{abstract}
\noindent Non-coplanar antiferromagnets (AFMs) host topologically non-trivial, 3D spin architectures that are highly desirable platforms for next-generation spintronics. While their exotic spin configurations enable robust electronic readout via emergent phenomena like the anomalous Hall effect, achieving deterministic ``write-in" control remains a critical challenge. State stabilization in ferromangetic devices traditionally relies on the exchange bias (EB) effect engineered within artificial heterostructures. Although intrinsic EB has been observed in monolithic collinear and planar non-collinear AFM systems, its realization within a highly frustrated, three-dimensional non-coplanar AFM remains an unexplored frontier. Here, we report the observation of intrinsic exchange bias within the bulk non-coplanar AFM phase of the transition metal dichalcogenide intercalation compound Co$_{0.27}$TaS$_2$. Through a combination of targeted under-intercalation and kinetic cooling protocols, we induce structural misregistration, where Co centers occupy forbidden Wyckoff sites, to break long-range intercalant registry. This chemical disorder generates a rugged, non-ergodic free-energy landscape, evidenced by slow relaxation dynamics and thermomagnetic irreversibility characteristic of a canonical spin glass. 
Our results demonstrate that this frustrated manifold acts as a pinning reservoir, engendering a strong, anisotropic exchange bias specifically within the non-coplanar magnetic ground state. These findings establish solid-state disorder engineering as a powerful chemical pathway for enabling deterministically controlled topological AFM spintronics.
\end{abstract}

\section{Introduction}

Historically, antiferromagnetic (AFM) materials were widely considered technologically irrelevant because their perfectly compensated magnetic moments yield zero net macroscopic magnetization.\cite{Neel1971nobel} However, driven by intrinsic advantages over conventional ferromagnets (FMs), a recent paradigm shift has positioned AFMs at the frontier of modern spintronics\cite{jungwirth2016AFMspintronics,din2024AFMspintronics}—technologies that process and store information by manipulating an electron's spin instead of, or in addition to, its charge.\cite{dieny2020opportunities,guo2021spintronics,jungwirth2026altermagnetic} Compared to FMs, AFMs are more robust to external magnetic interference, produce no parasitic stray fields (enabling ultrahigh density device integration), and exhibit ultrafast spin dynamics that enable operational switching speeds in the terahertz regime.\cite{baltz2018AFMspintronics,Jungfleisch2018perspectives} Despite these promises, exploiting traditional collinear AFMs, where neighboring spins point strictly parallel or antiparallel along a single axis, is challenging due to a fundamental bottleneck that makes it challenging to read out their internal magnetic states.\cite{zeleny2018spin}

An elegant approach to overcome these limitations is through the exploration of AFMs in which geometric frustration in the crystal lattice forces the magnetic moments into more complex configurations. These include cases where spins point in multiple directions within a 2D plane (non-collinear AFMs)\cite{rimmler_non-collinear_2024,smejkal2022anomalous} or the spins twist into 3D architectures that are not confined to a single plane (non-coplanar AFMs).\cite{takagi_spontaneous_2023,zhu2024observation} In three-dimensional, non-coplanar AFMs, any three neighboring spins subtend a nonzero solid angle, a geometric property known as scalar spin chirality.\cite{gembe2023noncoplanar,takagi_spontaneous_2023,go2025scalar,zager_double-q_2023} Crucially, owing to the topologically nontrivial internal electronic band geometry and the motion of electrons moving through this chiral spin landscape, their wavefunctions acquire a quantum mechanical phase (the Berry phase)\cite{taguchi2001spin,nagaosa2010AHE,machida2010time,franz2014real} that acts on them like a  fictitious internal magnetic field. Consequently, these materials allow for straightforward readout of their spin configurations through robust emergent electronic transport and magneto-optical phenomena. Chief among these is a finite anomalous Hall conductivity, which manifests itself during the flow of electrical current as the spontaneous generation of a transverse electrical voltage in the absence of an externally applied magnetic field.\cite{nagaosa2010AHE,ghimire_large_2018,lachman_exchange_2020,smejkal2022anomalous,taguchi2001spin,xie_anomalous_2025} This anomalous Hall effect—and the related magneto-optic Kerr effect\cite{higo2018MOKE,feng2020MOKE}—signal provides a direct read-out of the internal magnetic state.

While the complex topology of these materials effectively resolves the readout problem, integration into practical memory and computing architectures concurrently demands deterministic control over the write-in process. In conventional magnetic technologies, controlling the switching process and stabilizing a specific magnetic state can be achieved using the exchange bias (EB) effect, which manifests as a built-in horizontal shift of the material's magnetic hysteresis loop.\cite{Meiklejohn1956new,nogues_exchange_1999,gider1998magnetic,skumryev2003beating} Traditionally, EB is engineered artificially using thin-film heterostructures that couple a FM layer to an AFM layer, with the view that pinned spins at the AFM–FM interface dictate the magnetic orientation.\cite{spaldin2010exchange,mauri1987simple} Recently, however, it has become evident that this canonical multilayer paradigm is not strictly necessary. Because the EB effect fundamentally arises from frustrated and slowly relaxing (glassy) magnetic environments—also present at inherently atomically disordered FM–AFM interfaces—it can emerge as an intrinsic, bulk property within structurally monolithic single-phase materials and recent studies indicate that the spin glass may be the principal ingredient for EB.\cite{kong_near_2023,malozemoff1987random,ali2007exchange} An intrinsic exchange bias has recently been observed in structurally frustrated collinear AFMs, like the intercalated transition metal dichalcogenide (TMD) Fe$_{1/3}$NbS$_2$,\cite{maniv_exchange_2021} as well as in planar non-collinear kagome structure AFMs such as Mn$_3X$ ($X$ = Ge, Sn).\cite{Qian2014exchange,zhou2020exchange} By comparison, demonstrating an intrinsic exchange bias within a three-dimensional non-coplanar antiferromagnet, which hosts the most structurally and topologically complex spin architectures, has remained underexplored. Recently, large EB has been observed in off-stoichiometric \ch{Co_{\textit{x}}NbS2} arising from coupling between the spin-glass and underlying AFM order,\cite{mondal_large_2026} where the AFM order is predicted to be non-coplanar\cite{takagi_spontaneous_2023,cho_composition-dependent_2026,kirstein_topological_2025,dong_simple_2024,okamura_giant_2026,luo_discovery_2026}.

TMD intercalation compounds provide a highly tunable solid-state chemical platform for engineering complex magnetic behaviors.\cite{hulliger_magnetic_1970,van_laar_magnetic_1971,di_salvo_metal_1973,boswell_ordering_1978,parkin_3_1980,friend1987electronic,rao1979,eibshutz1981,marseglia1983,Togawa2012,Checkelsky2008,Vannette2009,dyadkin_structural_2015,Chen2016f,choe2019magnetotransport,xie_structure_2022,park_composition_2024,mandujano_evolution_2025} In these materials, the macroscopic magnetic response emerges directly from the periodic arrangement of the transition metal intercalant ions residing between TMD layers, forming ``superlattices" which extend the size of the unit cells compared to the native host TMD lattice. Represented by the general formula, $T_xMCh_2$ (where $T = 3d$ metal, $M = 4d/5d$ metal, $Ch$ = S, Se, and $0<x\leq0.5$), these compounds are traditionally presumed to host specific commensurate in-plane superlattices: $2a \times 2a$ and $\sqrt{3}a \times \sqrt{3}a$ (relative to the host $a$ lattice parameter) for $x = 1/4$ and $x = 1/3$, respectively.\cite{xie_structure_2022} However, contrary to this conventional wisdom that stoichiometry deterministically (and even exclusively) dictates the final superlattice configuration, recent studies explain how synthesis conditions can exert a tremendous influence on the local intercalant order.\cite{craig_modeling_2025,xie_anomalous_2025} Specifically, the cooling rates employed during chemical vapor transport (CVT) crystal growth serve as crucial kinetic control knobs to tailor these superlattice configurations, allowing substantial structural diversity and localized chemical disorder to be intentionally trapped within the lattice even at idealized macroscopic stoichiometries. In some systems, disorder arises locally through irregular intercalant occupancy\cite{goodge_consequences_2023,liu_modifying_2025} or long-range modulation of the intercalant stacking order,\cite{fender_unconventional_2025} while in others it appears through the coexistence of multiple ordered superlattices.\cite{xie_anomalous_2025}

\begin{figure*}[htb]
\centering
\includegraphics[width=3.33in]{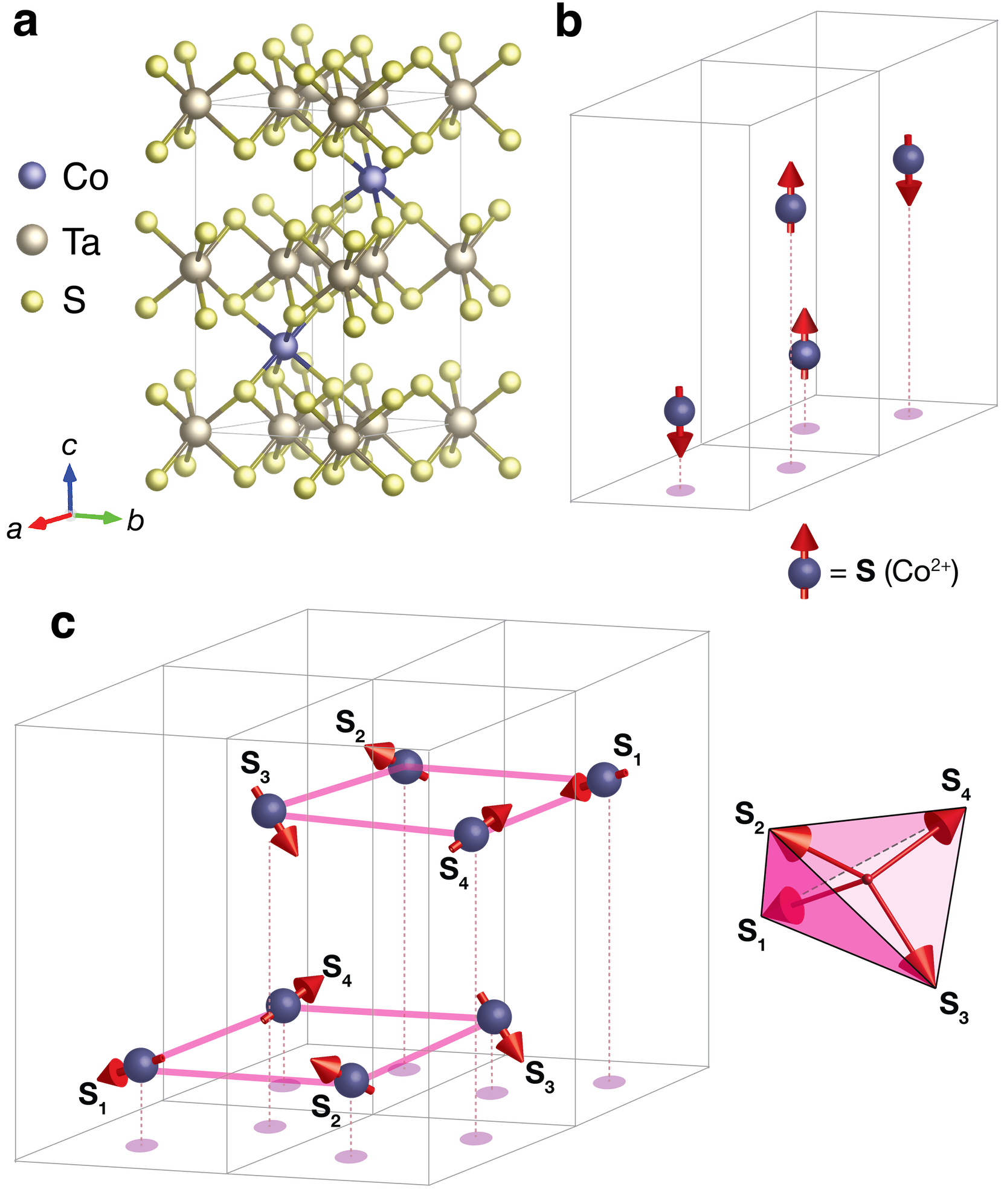}
  \caption{(a) Crystal structure of stoichiometric \ch{Co_{0.33}TaS2} in the conventional $P6_322$ space group. The unit cell borders are depicted with grey lines. (b,c) The proposed spin structures of \ch{Co_{\textit{x}}TaS2} ($x$ $\lesssim$ 0.33) at relatively low fields based on neutron diffraction\cite{park_composition_2024} and optical dichroism \cite{kirstein_tunable_2026}. The grey lines outline the atomic unit cell for a $\sqrt{3}a \times \sqrt{3}a$ superlattice and only Co ions are shown along with the corresponding directions of total spin, $\mathbf{S}$, on each Co$^{2+}$ ion. Panel (b) shows the higher temperature ($T_{N1} \sim 38$ K) collinear (stripe, single-$\mathbf{Q}$) AFM magnetic structure. Panel (c) illustrates the lower temperature  ($T_{N2} \sim 26$ K) non-coplanar (triple-$\mathbf{Q}$) AFM, with the quasi-tetrahedral four spin-sublattice configuration depicted to the right.}
  \label{fig:1}
\end{figure*}

The intercalation compound Co$_{x}$TaS$_2$ exemplifies this structural sensitivity, exhibiting a remarkably rich magnetic landscape even within a narrow stoichiometry range centered around $x\approx 1/3$ characterized by competing magnetic phases that appear highly dependent on exact stoichiometry and temperature while ostensibly displaying the same crystal structure with a $\sqrt{3}a \times \sqrt{3}a$ superlattice in space group $P6_322$ (Figure \ref{fig:1}a, Table S1).\cite{takagi_spontaneous_2023,park_tetrahedral_2023,park_composition_2024,dong_simple_2024,meng_spontaneous_2025,kirstein_tunable_2026} The complex magnetic configurations in these systems are formally described by magnetic propagation vectors ($\mathbf{Q}$). A single-$\mathbf{Q}$ state corresponds to a simple collinear magnetic structure, where the spin modulation propagates along one crystallographic direction. In contrast, a triple-$\mathbf{Q}$ state arises from the simultaneous superposition of three magnetic propagation vectors that produce an out-of-plane tilting to form a highly complex, 3D non-coplanar arrangement required to generate scalar spin chirality. Recent neutron diffraction studies\cite{park_composition_2024} suggest that underdoped Co$_{1/3}$TaS$_2$, specifically Co$_{x}$TaS$_2$ with $0.30 \leq x \leq 0.325$, hosts a temperature-dependent transition from a collinear single-$\mathbf{Q}$ (stripe) AFM phase (Figure \ref{fig:1}b) to a non-coplanar triple-$\mathbf{Q}$ (tetrahedral) AFM ground state (Figure \ref{fig:1}c). This behavior is distinct from stoichiometric or overdoped crystals ($x \geq 0.33$), which are proposed to display a helical AFM order.\cite{park_composition_2024}

Building on this structural framework and our previous results exploiting disorder in TMD intercalation compounds,\cite{kong_near_2023,goodge_consequences_2023,craig_modeling_2025,xie_anomalous_2025} we tailored crystal growth conditions to chemically target a predominant $\sqrt{3}a \times \sqrt{3}a$ intercalant configuration at a Co-deficient stoichiometry, $x < 0.33$. We hypothesized that the deliberate introduction of substantial intercalant disorder within an average $\sqrt{3}a \times \sqrt{3}a$ superlattice structure would create a non-ergodic magnetic system capable of supporting an exchange biased non-coplanar AFM. Here we show that single crystals of \ch{Co_{0.27}TaS2} indeed predominantly possess a $\sqrt{3}a\times\sqrt{3}a$ intercalant superlattice but with significant cobalt disorder and irregular Co site occupancy. This disorder slightly suppresses but does not eliminate the underlying long-range magnetic order; \ch{Co_{0.27}TaS2} single crystals also exhibit the cascade of AFM ordering displayed by slightly underdoped Co$_{0.33}$TaS$_2$. Below a Néel temperature ($T_{N1}$) of 32 K, the material initially orders into a conventional collinear single-$\mathbf{Q}$ (stripe) phase. Upon further cooling below $T_{N2}$ of 9 K, Co$_{0.27}$TaS$_2$ transitions into the non-coplanar, triple-$\mathbf{Q}$ (tetrahedral) configuration. Crucially, we find that the localized intercalant disorder within this non-coplanar regime also induces a slow-relaxation, spin-glass-like behavior that engenders a strong exchange bias. We further demonstrate that this exchange bias is intimately related to the frustrated topological state, as the bias vanishes entirely when the system is warmed past $T_{N2}$ and reverts to the proximal collinear single-$\mathbf{Q}$ configuration. These findings not only highlight a novel solid-state chemistry pathway for manipulating topologically nontrivial spin textures via disorder engineering, but also establish a versatile materials foundation for deterministic write-in control in advanced antiferromagnetic spintronics.

\section{Results and Discussion}

\begin{figure*}[htbp]
\centering
\includegraphics[width=\textwidth]{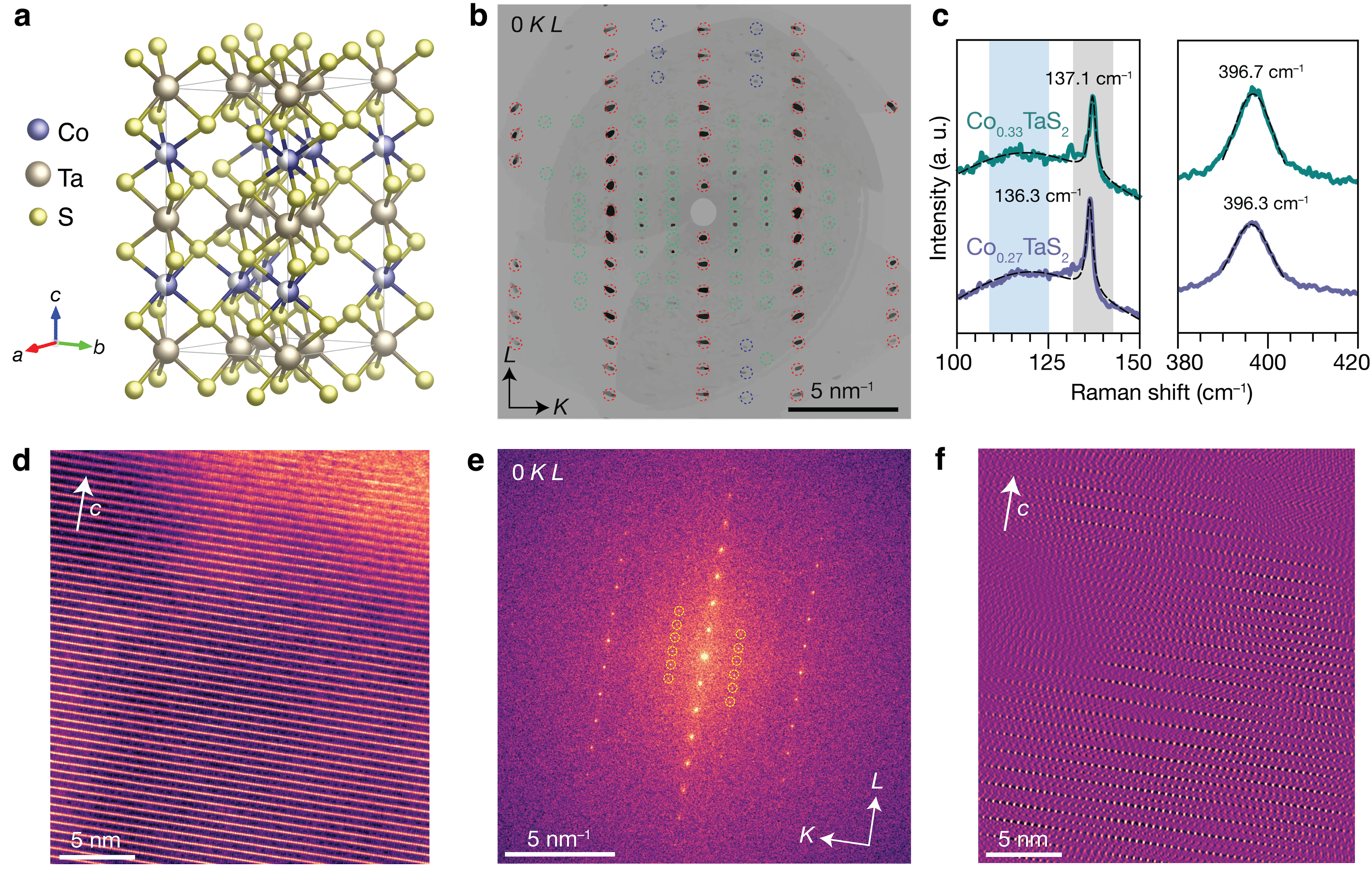}
  \caption{(a) Crystal structure of \ch{Co_{0.27}TaS2} refined from single crystal X-ray diffraction data, showing that Co ions occupy interstitial sites associated with the expected $\sqrt{3}a \times \sqrt{3}a$ superlattice in addition to partial occupancy of interstitial sites above and below Ta ions (i.e., $2c$ and $2b$ Wyckoff sites). (b) Reconstructed (0$KL$) scattering plane from single-crystal X-ray diffraction of \ch{Co_{0.27}TaS2}. Bragg peaks associated with the $2H$-\ch{TaS2} host lattice, $\sqrt{3}a \times \sqrt{3}a$, and $2a \times 2a$ superlattices are highlighted by dashed red, green, and blue circles, respectively. (c) Raman spectra of \ch{Co_{0.33}TaS2} and \ch{Co_{0.27}TaS2} highlighting the relevant regions for the modes associated with $\sqrt{3}a \times \sqrt{3}a$ (shaded black region) and $2a \times 2a$ (blue shaded region) superlattice orderings and $A_{1}$ phonon modes. The Raman shift values were obtained from Lorentzian fits (dashed black lines). (d) HAADF-STEM image along the [100] projection of a \ch{Co_{0.27}TaS2} cross-sectional lamella. (e) Fast Fourier transform (FFT) of the HAADF-STEM image in d with the $\sqrt{3}a\times\sqrt{3}a$ Bragg reflections highlighted in yellow. (f) The inverse-FFT of the pattern in e, where a mask is used on the $\sqrt{3}a\times\sqrt{3}a$ Bragg spots to identify the regions where Co ions order in a $\sqrt{3}a\times\sqrt{3}a$ superlattice (bright regions).}
  \label{fig:2}
\end{figure*}

Guided by recent theoretical models of the thermodynamic phase diagram for transition metal-intercalated TMDs,\cite{craig_modeling_2025} we targeted under-intercalated $\text{Co}_x\text{TaS}_2$ ($x < 0.33$) to stabilize the $\sqrt{3}a \times \sqrt{3}a$ superlattice required for non-coplanar AFM order (Figure 1c). To promote intercalant disorder, we employed a highly under-stoichiometric precursor ratio (0.30 molar eq. Co) and a relatively rapid cooling rate ($\sim 1\,^\circ$C/min) following chemical vapor transport (CVT) growth (see Methods). Elemental analysis via SEM-EDS confirmed a final composition of \ch{Co_{0.27}TaS2} (Figure S4, Table S5). While single-crystal X-ray diffraction (SC-XRD) refines to the Sohncke Class III space group $P6_322$ associated with the $\sqrt{3}a \times \sqrt{3}a$ superlattice, the distribution of electron density reveals significant structural divergence from the ideal case (see Table S1 and S3 and Supporting Information Section S1.1). In stoichiometric \ch{Co_{0.33}TaS2} (Figure S3, Table S4), Co ions exclusively occupy the Wyckoff $2c$ or $2d$ sites (Figure \ref{fig:1}a, Table S2).\cite{xie_structure_2022} In contrast, our \ch{Co_{0.27}TaS2} crystals also exhibit persistent electron density at the Wyckoff $2b$ positions (Figure \ref{fig:2}a, Table S3), which are normally vacant in \ch{Co_{0.33}TaS2}, indicating partial occupancy of pseudo-octahedral sites that do not conform to the $\sqrt{3}a \times \sqrt{3}a$ registry. This structural misregistration implies a long-range incoherence in the intercalant lattice. Structural models attempting to incorporate mixed $2a \times 2a$ and $\sqrt{3}a \times \sqrt{3}a$ domains failed to produce satisfactory refinements, further supporting a model of intrinsic intercalant disorder rather than discrete phase separation and providing the necessary conditions for the non-ergodic magnetic behavior discussed below.

To investigate the long-range atomic order and periodicity of the intercalant lattice in more detail, we analyzed reconstructed reciprocal space images from SC-XRD (Figure \ref{fig:2}b and Figure S2). The $(0KL)$ reconstructed scattering plane displays reflections corresponding to the $2H$-\ch{TaS2} host lattice (red circles) and the $\sqrt{3}a\times\sqrt{3}a$ superlattice (green circles). Additional reflections are observed that are superficially consistent with a $2a\times2a$ superlattice (blue circles). However, these reflections are observed exclusively at high $L$, indicating that these spots may instead arise from disorder or reciprocal-space multiple-scattering effects, such as Renninger ``Umweganregung" effects,\cite{renninger_umweganregung_1937,williams_transmission_2009} rather than a discrete $2a\times2a$ phase. These additional features are entirely absent in stoichiometric \ch{Co_{1/3}TaS2} crystals (Figure S1). Further structural validation is provided by Raman spectroscopy (Figure \ref{fig:2}c, S5 and S6), which displays a prominent mode around 136 cm$^{-1}$, characteristic of the $\sqrt{3}a\times\sqrt{3}a$ ordering, alongside a broad feature centered around 118 cm$^{-1}$. To spatially resolve this structural heterogeneity, we employed high-angle annular dark field scanning transmission electron microscopy (HAADF-STEM) imaging of cross-sectional samples along the [100] projection (Figure \ref{fig:2}d, Figure S9). Fast Fourier transforms (FFT) of the images (Figure \ref{fig:2}e) confirm the $\sqrt{3}a\times\sqrt{3}a$ superlattice (green circles). Notably, inverse-FFT (IFFT) reconstructions (Figure \ref{fig:2}f) using the $\sqrt{3}a\times\sqrt{3}a$ superlattice spots as a mask reveal a landscape of clustered $\sqrt{3}a \times \sqrt{3}a$ domains interspersed with regions lacking coherent intercalant registry. This real-space evidence confirms an inhomogeneously ordered lattice where $\sqrt{3}a \times \sqrt{3}a$ Co registry persists only over short to medium length scales.

\begin{figure*}[htbp]
\centering
\includegraphics[width=\textwidth]{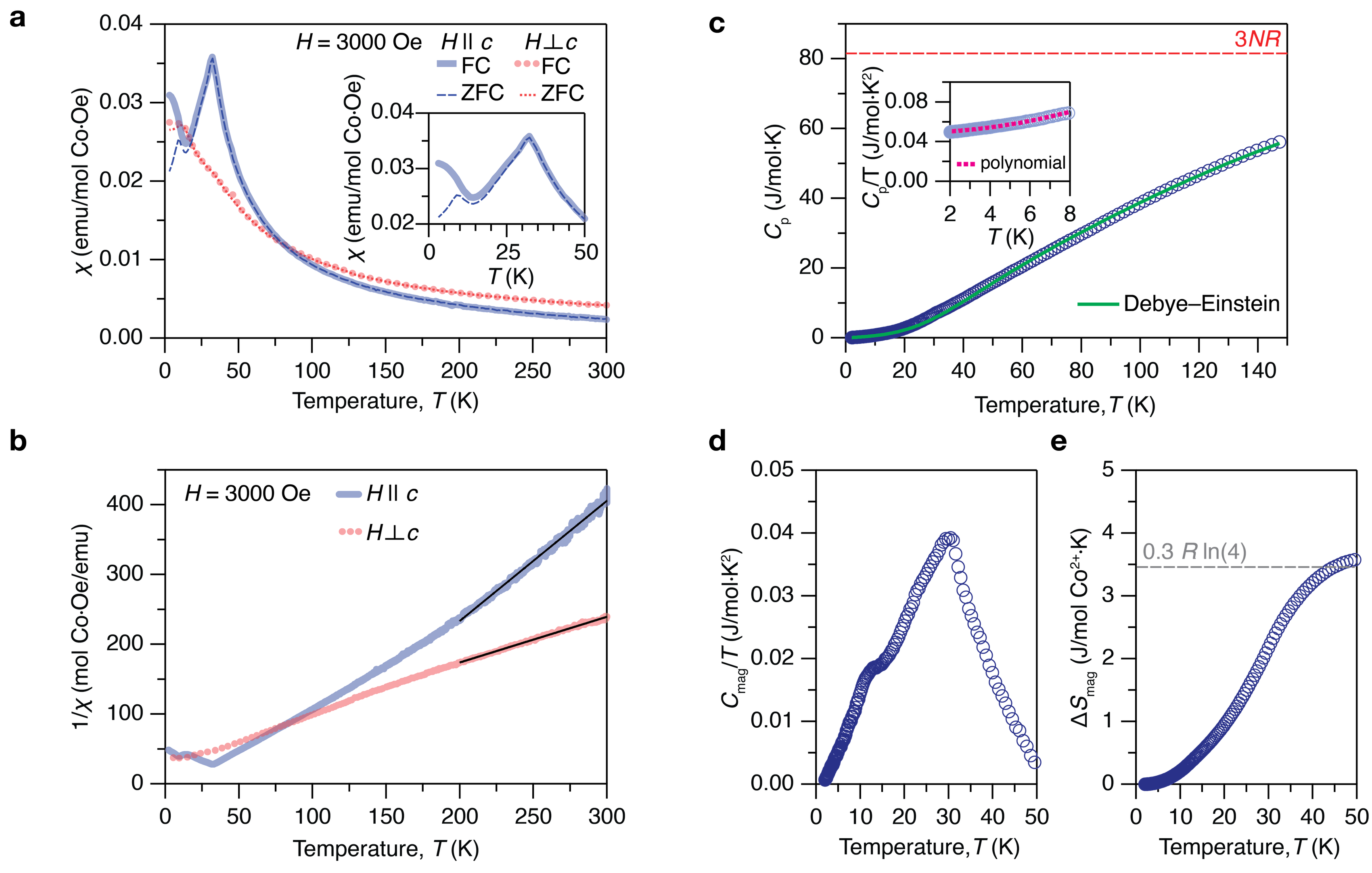}
  \caption{(a) Zero-field and field cooled (ZFC and FC, respectively) molar magnetic susceptibility, $\chi$, of \ch{Co_{0.27}TaS2} as a function of temperature with a 3000 Oe field applied parallel to the $c$-axis ($H\parallel c$) and perpendicular to the $c$-axis ($H \perp c$). Inset is a close-up of the ZFC and FC $\chi(T)$ with $H\parallel c$. (b) Inverse molar magnetic susceptibility with a 3000 Oe field applied parallel and perpendicular to the $c$-axis. Black lines depict fits to the Curie–Weiss expression. (c) Specific heat capacity of \ch{Co_{0.27}TaS2} as a function of temperature, where the Dulong–Petit limit is shown as a red-dashed line and the data is fit to a general polynomial and a Debye–Einstein model. The inset, plotted as $C_p/T(T)$, demonstrates the especially large electronic contributions (Sommerfeld coefficient). (d) Magnetic component of the specific heat capacity that demonstrates two bulk-phase transitions. (e) The magnetic entropy obtained from integrating the data in (d) with respect to temperature.}
  \label{fig:3}
\end{figure*}

Having established the spatial coexistence of $\sqrt{3}a \times \sqrt{3}a$ clusters and disordered intercalant regimes, we investigated the macroscopic magnetic response of \ch{Co_{0.27}TaS2} (Figure \ref{fig:3}a, S18). Zero-field cooled (ZFC) molar magnetic susceptibility, $\chi$, measurements with the magnetic field, $H$, oriented parallel to the crystallographic $c$-axis ($H \parallel c$) reveal two distinct magnetic anomalies at $T_{\text{N}1} = 32$ K and $T_{\text{N}2} = 9$ K. These features are qualitatively consistent with the cascade of phases observed in stoichiometric \ch{Co_{1/3}TaS2} (Figure S15): a collinear single-$\mathbf{Q}$ phase (Figure \ref{fig:1}b) stabilizes below $T_{\text{N}1}$ and a non-coplanar, tetrahedral triple-$\mathbf{Q}$ ground state (Figure \ref{fig:1}c) emerges below $T_{\text{N}2}$ at low fields.\cite{takagi_spontaneous_2023, park_tetrahedral_2023,kirstein_tunable_2026} The low magnitude of $\chi$ suggests that both transitions are predominantly AFM in nature, despite the structural disorder. Notably, the field-cooled, FC, $\chi$($T$) demonstrates a pronounced thermomagnetic irreversibility (ZFC–FC bifurcation) specifically below $T_{\text{N}2}$, whereas the $T_{\text{N}1}$ transition remains reversible. While such  bifurcations in \ch{Co_{1/3}TaS2} have been previously ascribed to a small, symmetry-allowed net magnetization within the triple-$\mathbf{Q}$ phase,\cite{park_tetrahedral_2023,meng_spontaneous_2025} the behavior in our under-stoichiometric samples is also consistent with the freezing of metastable states in a non-ergodic or spin-glass-like manifold induced by frustration.\cite{mydosh_spin_2014,binder_spin_1986} A similar, albeit weaker, bifurcation is observed for $H \perp c$ below $T_{\text{N}2}$ (Figure 3a). A salient distinction between our \ch{Co_{0.27}TaS2} crystals and the data on stoichiometric \ch{Co_{1/3}TaS2} in the literature\cite{park_field-tunable_2022,park_tetrahedral_2023,takagi_spontaneous_2023} is the substantial suppression of both Néel temperatures and the relative increase in susceptibility at $T_{\text{N}1}$ compared to $T_{\text{N}2}$ (Figure S15), reflecting the modification of exchange interactions and the onset of frustration in the Co-deficient material.

Analysis of the high-temperature susceptibility via the Curie–Weiss law reveals a strong magnetic anisotropy (Figure \ref{fig:3}b). For $H \parallel c$, a positive Weiss constant ($\Theta_W = 65.8$ K) is obtained alongside an effective magnetic moment ($\mu_{\text{eff}}$) of $2.11,\mu_{\textrm{B}}$. Conversely, for $H \perp c$ the fit yields a negative $\Theta_\textrm{W}$ of $-65.7$ K and a larger $\mu_\textrm{eff}$ of 3.44 $\mu_\textrm{B}$. The Weiss constants obtained for \ch{Co_{0.27}TaS2} differ markedly from those obtained for stoichiometric \ch{Co_{1/3}TaS2} (Figure S16), which are negative irrespective of the orientation of $H$. The observation of near-equal but opposite $\Theta_\textrm{W}$ suggests that \ch{Co_{0.27}TaS2} hosts competing exchange interactions: predominantly ferromagnetic interactions along the $c$-axis and antiferromagnetic interactions in the $ab$-plane.\cite{mugiraneza_tutorial_2022} The extracted $\mu_\textrm{eff}$ values are suppressed relative to the theoretical spin-only value for high-spin Co$^{2+}$ (3.87 $\mu_\textrm{B}$)\cite{mandujano_itinerant_2024,parkin_magnetic_1983}—a likely result of the ligand field and covalency in intercalant–host bonding. Furthermore, the calculated frustration factor ($f=\frac{|\Theta_\textrm{W}|}{T_\textrm{N2}}\approx7$) indicates considerable magnetic frustration.\cite{park_field-tunable_2022} Taken together with the complex magnetic environment evinced by sign-changing $\Theta_\textrm{W}$ values, this high degree of frustration provides the landscape required for the emergence of the non-coplanar textures and the non-ergodic behavior observed at lower temperatures.

To further probe the thermodynamic landscape of \ch{Co_{0.27}TaS2}, we performed temperature dependent specific heat, $C_p$, measurements (Figure \ref{fig:3}c). The lattice and electronic contributions were modeled using a combined Debye–Einstein formulation: 

\begin{equation}
 C_{el}+C_{lattice} = \gamma T + 9 a\textrm{R} \left( \frac{T}{\Theta_\textrm{D}} \right)^3
\int_0^{\Theta_\textrm{D}/T}
\frac{x^4 e^x}{(e^x - 1)^2} \, dx + 3 n\textrm{R} 
\frac{(\Theta_\textrm{E}/T)^2 e^{\Theta_\textrm{E}/T}}
{(e^{\Theta_\textrm{E}/T} - 1)^2}
 \label{eq:debye-einsten}
\end{equation}

\noindent with the electronic coefficient ($\gamma$) and phonon contribution ($\beta$) determined from a low-temperature polynomial fit, $C_p(T) = \gamma T + \beta T^3$ (Figure \ref{fig:3}c, inset).\cite{mandujano_itinerant_2024} Notably, we extracted an exceptionally large electronic coefficient of $\gamma$ = 49.12(7) mJ mol$^{-1}$ K$^{-2}$, which is approximately an order of magnitude higher than values reported for related intercalated TMDs.\cite{mandujano_itinerant_2024,hall_magnetic_2021,liu_superconductivity_2021,schlicht_superconducting_2001} This significant enhancement in $\gamma$ likely originates from the high degree of intercalant disorder introducing glassy magnetic contributions to the linear term.\cite{Mirza1985magnetic,Banerjee2009excess} The phonon contribution, $\beta \approx 0.330(2)\,\text{mJ mol}^{-1}\,\text{K}^{-4}$, yields a Debye temperature, $\Theta_{\text{D}}$, of $268.0(7) \text{K}$ (determined from $\Theta_{\text{D}} =\left[{12 \pi^4\textrm{NR}}/{5\beta}\right]^{1/3}$, where N = $a + n$ is the total number of atoms per formula unit). 
The Einstein temperature, $\Theta_{\text{E}}$, was refined to 553.7(36) K. These values are broadly consistent with, though slightly higher than, other 3\textit{d} transition metal-intercalated TMDs.\cite{mandujano_itinerant_2024,hall_magnetic_2021,schlicht_superconducting_2001}

After subtracting the calculated $C_{\text{lattice}} + C_{\text{el}}$ from the total heat capacity, the remaining magnetic contribution ($C_{\text{mag}}$) clearly resolves two peaks corresponding to $T_{\text{N}1}$ and $T_{\text{N}2}$ (Figure \ref{fig:3}d), confirming the bulk nature of the magnetic phase transitions.\cite{park_tetrahedral_2023,takagi_spontaneous_2023,park_field-tunable_2022} Integration of the $C_{\text{mag}}/T$ data (Figure \ref{fig:3}e) shows that only about 30\% of theoretical entropy for a high-spin $S = 3/2$ $\text{Co}^{2+}$ system (i.e., $R\ln\left[2S+1\right]=R\ln4$) is recovered by $T_{\textrm{N1}}$. While such reduced entropy is a known feature of some triangular lattice Co-intercalated TMDs,\cite{mandujano_itinerant_2024} it is also indicative of substantial magnetic frustration and the presence of degenerate ground states, which are hallmarks of a non-ergodic system where the full magnetic degrees of freedom are not released at the phase transitions.\cite{ke_nonmonotonic_2007,lau_zero-point_2006} 


\begin{figure*}[htbp]
\centering
\includegraphics[width=\textwidth]{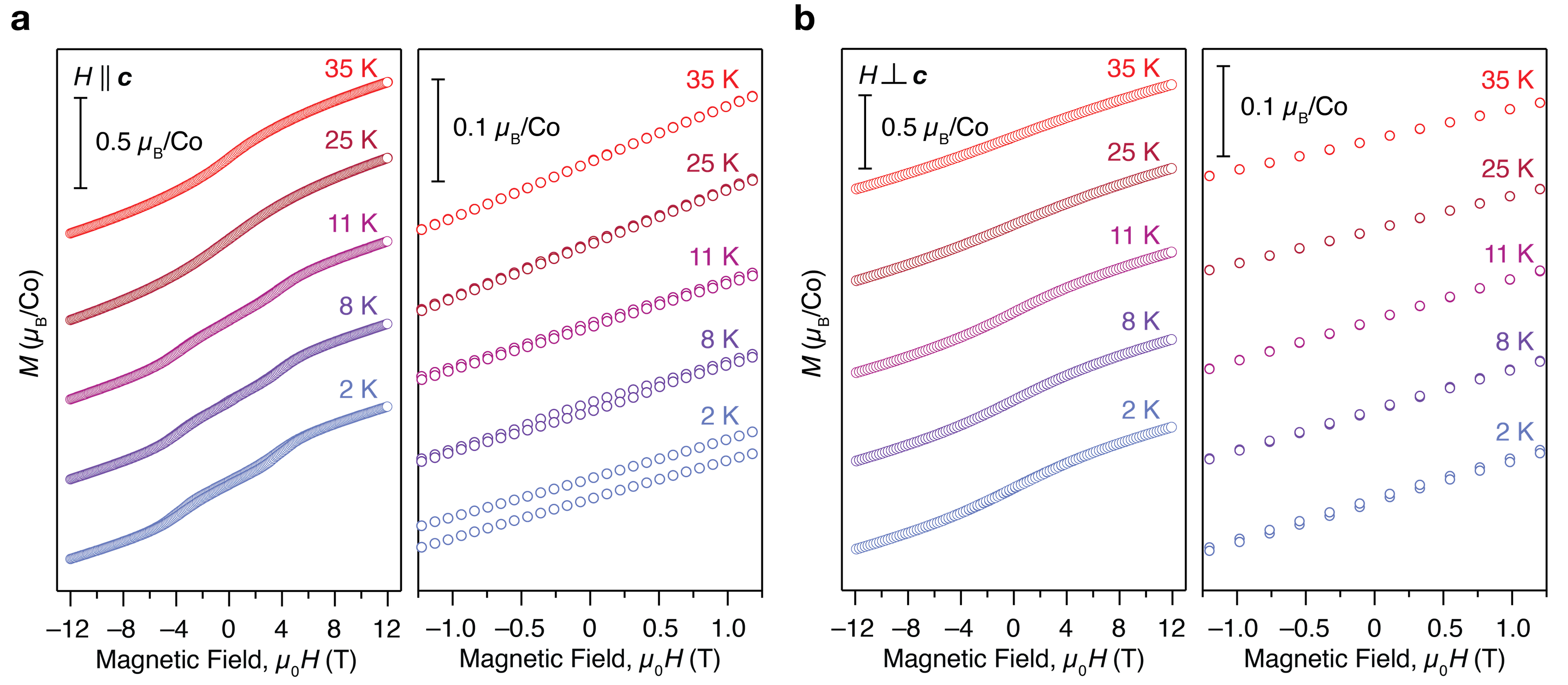}
  \caption{Field ($H$)-dependent magnetization, $M$, of \ch{Co_{0.27}TaS2} at temperatures from 2 K to 35 K with the field oriented (a) parallel to the $c$-axis, and (b) perpendicular to the $c$-axis.}
  \label{fig:4}
\end{figure*}

The field-dependent magnetic response of $\text{Co}_{0.27}\text{TaS}_2$ also reveals a highly anisotropic and non-ergodic landscape (Figure \ref{fig:4}). Magnetization does not reach saturation up to $\mu_0H = 12$ T for either orientation, attaining a maximum of only 0.4 $\mu_\textrm{B}$/Co$^{2+}$ for $H \parallel c$. A clear hysteresis loop emerges in the out-of-plane ($H \parallel c$) configuration below $T_{\text{N}2}$ (Figure \ref{fig:4}a), whereas the in-plane ($H \perp c$, Figure \ref{fig:4}b) response remains strictly reversible. Furthermore, we observe anomalies at $ \mu_0H \geq 4$ T that are indicative of metamagnetic transitions, consistent with the field-induced phase evolution reported for stoichiometric \ch{Co_{1/3}TaS2} (Figure S17)\cite{kirstein_tunable_2026,takagi_spontaneous_2023,park_field-tunable_2022}. Above $T_{\text{N}1}$, the system transitions toward a paramagnetic regime, though subtle features persist which likely reflect vestiges of the high-field ordered states. Crucially, while ZFC magnetization loops close upon field reversal, FC loops exhibit a persistent failure to close (Figure S19). This lack of closure in the FC state provides further evidence for a non-ergodic free energy landscape in \ch{Co_{0.27}TaS2} where local minima trap the system in metastable configurations, characteristic of a frustrated spin-glass manifold that sets the stage for the observed exchange bias.\cite{zhou_energy_2009}

\begin{figure*}[htbp]
\centering
\includegraphics[width=\textwidth]{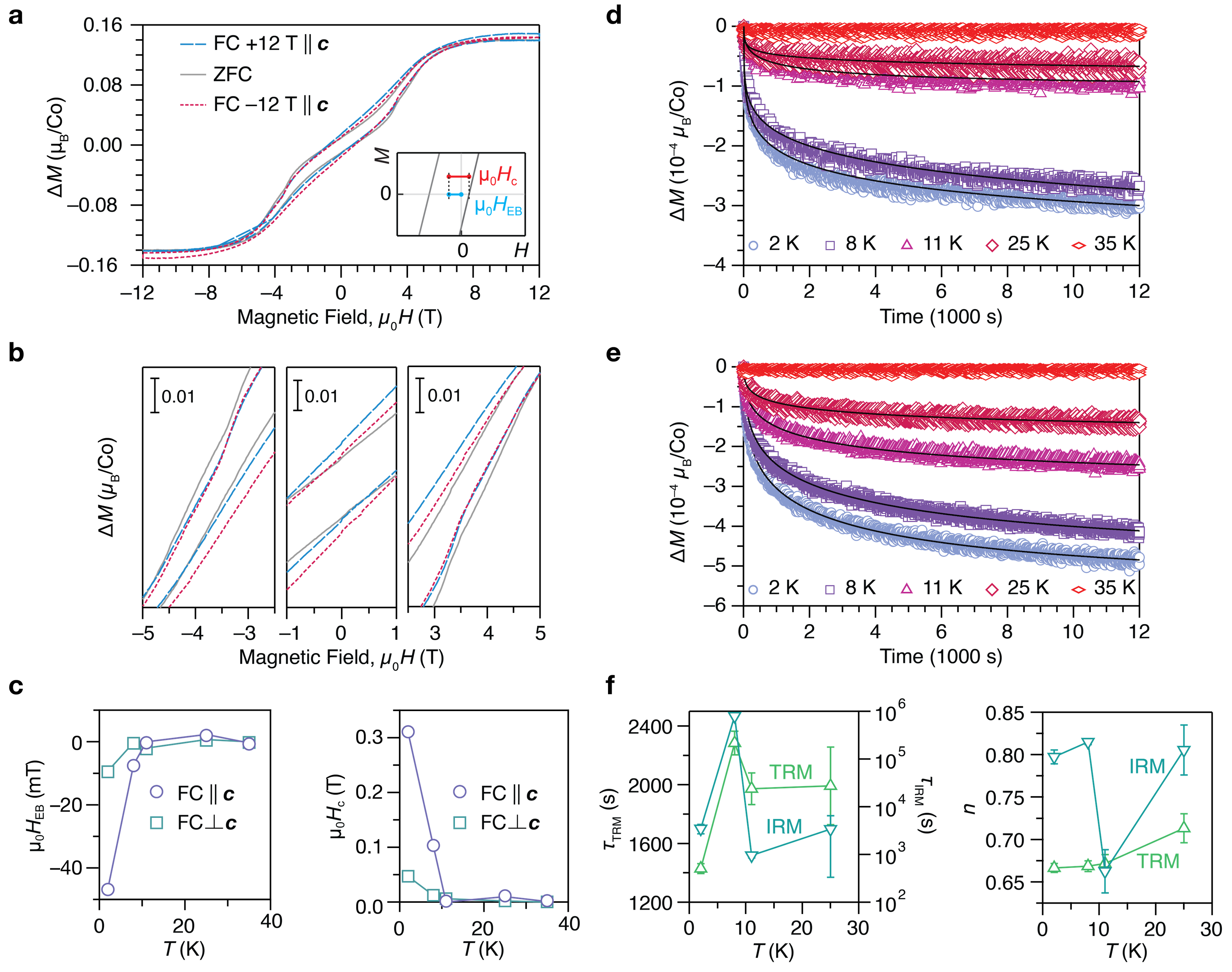}
  \caption{(a) Plots of magnetization parallel to the $c$-axis as a function of applied magnetic field for \ch{Co_{0.27}TaS2} after a linear antiferromagnetic background was subtracted from the magnetization. Crystals were either cooled from 300 K to 2 K in zero field (ZFC), cooled from 300 to 2 K in the presence of a +12 T magnetic field (FC +12 T), or cooled from 300 to 2 K in the presence of a $-12$ T magnetic field (FC $-12$ T). The inset depicts the determination of exchange bias field, $\mu_0H_{EB}$ and coercive field, $\mu_0H_c$. (b) Expanded views of the magnetization curves in (a) at select field ranges. (c) Exchange bias and coercive fields at various temperatures for a FC +12 T protocol where the field was applied parallel and perpendicular to the $c$-axis. (d,e) Isothermal remanent magnetization, IRM (d), and thermoremanent magnetization, TRM (e), measurements between 2 K and 35 K. Solid black lines show fits based on Eq. \ref{eq:stretched_exponential}. (f) Extracted parameters ($\tau$ and $n$) from (d) and (e) based on the stretched exponential function (Eq. \ref{eq:stretched_exponential}).}
  \label{fig:5}
\end{figure*}

While exchange bias (EB) is a cornerstone of interface engineering in FM/AFM heterostructures, its emergence as an intrinsic, single-phase phenomenon remains a frontier in magnetic materials research.\cite{maniv_exchange_2021,murphy_exchange_2021,nogues_exchange_1999,lachman_exchange_2020} As shown in Figures \ref{fig:5}a and b, isothermal magnetization loops for \ch{Co_{0.27}TaS2} ($H\parallel c$) reveal a pronounced horizontal shift following FC protocols, a hallmark of intrinsic EB.  It is noteworthy that no such EB is observed in stoichiometric \ch{Co_{0.33}TaS2} crystals (Figure S17). Further, in \ch{Co_{0.27}TaS2}, this effect is highly anisotropic, appearing prominently for $H \parallel c$ but vanishing for the $H \perp c$ orientation (Figure S12). The magnitudes of the exchange bias field ($\mu_0H_{\text{EB}}$) and coercive field ($\mu_0H_{\text{c}}$) extracted from these loops (Figure \ref{fig:5}c) exhibit temperature dependencies qualitatively similar to those observed in the 2D metal-organic framework \ch{Mn3(C6S6)},\cite{murphy_exchange_2021} suggesting a common origin in frustrated spin systems. Notably, the exchange bias vanishes above $T_{\textrm{N2}}$, signifying the strong association of this behavior with the topological triple-\textbf{Q} phase. 

To probe the non-equilibrium dynamics driving this pinning effect, we performed isothermal remanent magnetization (IRM, Figure \ref{fig:5}d) and thermoremanent magnetization (TRM, Figure \ref{fig:5}e) measurements, plotted as $\Delta M = M_{\textrm{R}}(t) - M_{\textrm{R}}(0)$. The respective protocols used for the TRM and IRM measurements are detailed in the supporting information (Figure S13). The IRM decay profiles resolve into two distinct asymptotic regimes as $t \rightarrow \infty$ (Figure \ref{fig:5}d and S14a), which we attribute to the discrete energetic landscapes associated with the $T_{\text{N}1}$ and $T_{\text{N}2}$ transitions and their respective relaxation kinetics. Notably, this bifurcation is absent in the TRM data (Figure \ref{fig:5}e and S14b), where the system is cooled through both transitions under a biasing field. For both protocols, the relaxation behavior below $T_{\textrm{N1}}$ is well-described by a stretched exponential function 
\begin{equation}
 M_{\textrm{R}}(t) = M_0 + A\textrm{exp}[{-(t/\tau)^{1-n}}] 
 \label{eq:stretched_exponential}
\end{equation}
with time constants on the order of minutes (Figure \ref{fig:5}f, Tables S6 and S7), a hallmark of canonical spin glasses.\cite{mydosh_spin_2014,binder_spin_1986} At 35 K (above $T_{\text{N}1}$), the absence of remanence confirms the recovery of paramagnetic behavior.

These results indicate that \ch{Co_{0.27}TaS2 } possesses a rugged, multibasin free-energy landscape where the system becomes trapped in metastable states dictated by its thermomagnetic history. In this disordered regime, the EB likely arises from the coexistence of non-coplanar magnetic phases or domains below $T_{\text{N}2}$. Specifically, the field-cooling process preferentially populates certain local minima, driven by the Zeeman energy term ($E = -\boldsymbol{\mu} \cdot \mathbf{H}$), thereby creating the unidirectional anisotropy required to manifest a macroscopic exchange bias. The presence of two magnetic transitions suggests a complex, hierarchical energy surface where each phase contributes unique barriers to relaxation, further stabilizing the pinned magnetic state.

\section{Conclusions}

In summary, this work demonstrates that the magnetic landscape of cobalt-intercalated tantalum disulfide is governed by a complex interplay between topological spin textures and engineered intercalant disorder. By targeting an under-stoichiometric $\text{Co}_{0.27}\text{TaS}_2$ phase, we successfully stabilized a rare observation: a non-coplanar, triple-$\mathbf{Q}$ antiferromagnetic ground state that possesses an intrinsic, unidirectional exchange bias.

Structural analyses reveal that while the average structure conforms to a $\sqrt{3}a \times \sqrt{3}a$ intercalant superlattice, the real-space atomic arrangement is characterized by considerable misregistration of Co ions across $2c$ and $2b$ Wyckoff sites. This structural heterogeneity, resolving into clustered domains and localized vacancies, prevents the formation of a long-range coherent lattice and instead creates a rugged, non-ergodic free-energy landscape. The resulting magnetic frustration is evinced by a pronounced thermomagnetic irreversibility and slow relaxation dynamics (IRM/TRM) characteristic of a canonical spin glass. We propose that this spin-glass manifold acts as the intrinsic pinning reservoir necessary to manifest a macroscopic exchange bias within the non-coplanar AFM phase. 

This study further underscores that stoichiometry alone is an insufficient descriptor for the physics of intercalated TMDs; rather, the local intercalant registry and the resulting frustration are principal determinants of their thermodynamic and topological properties. These findings prompt us to propose that the diverse magnetic behaviors in these systems, previously attributed to global chemical composition, may instead originate from specific modes of superlattice disorder inherent to a sample's synthesis history, with composition establishing the structural phase space more generally. This insight suggests a new paradigm for quantum materials design: by decoupling structural registry from stoichiometry, it becomes possible to tailor the magnetic ground state and emergent phenomena through the kinetic control of intercalant order. These findings provide a chemical blueprint for engineering non-equilibrium magnetic states, offering a new pathway for the development of antiferromagnetic spintronics and memory devices based on complex spin topologies.

\section{Materials and Methods}
\subsection{Crystal Growth}
Single crystals of \ch{Co_{$x$}TaS2} were grown by chemical vapor transport with iodine as transport agent. Powders of elemental Co (-22 mesh, 99.995\%, Beantown Chemical), Ta (-100 mesh, 99.98\% metal basis, Nb 50 ppm, Alfa Aesar), S (99.999\%, Acros Organics), and \ch{I2} (99.999\%, Spectrum Chemicals) were used as received.

\noindent \textbf{Growth of \ch{Co_{0.33}TaS2} Sample}\\
Elemental Co (33.3 mg, 0.43 equiv.), Ta (230.0 mg, 1.00 equiv.), and S (82.3 mg, 2.00 equiv.) were sealed in a fused quartz ampule (16 mm inner diameter, 1 mm wall thickness, 15 cm long) under vacuum (approximately 1 $\times$ 10$^{-5}$ torr), along with 153.8 mg of \ch{I2} (approximately 5 mg/cm$^3$). The ampule was placed in a Thermo Scientific Lindberg/Blue M Split-Hinge three-zone tube furnace with the first and second zone (hot zone) maintained at 1050 $\degree$C and the third zone (cold growth zone) maintained at 850 $\degree$C for 14 days. The cold and hot zones were then switched, the previous hot zone (new cold zone) was cooled to 750 $\degree$C at a rate of 0.33 $\degree$C/min while the previous cold zone (new hot zone) was maintained at 850 $\degree$C, before both zones were cooled to 25 $\degree$C over the course of 2175 minutes.

\noindent \textbf{Growth of \ch{Co_{0.27}TaS2} Sample}\\
Elemental Co (22.6 mg, 0.30 equiv.), Ta (230.8 mg, 1.00 equiv.), and S (81.9 mg, 2.00 equiv.) were sealed in a fused quartz ampule (16 mm inner diameter, 1 mm wall thickness, 15 cm long) under vacuum (approximately 1 $\times$ 10$^{-5}$ torr), along with 154.7 mg of \ch{I2} (approximately 5 mg/cm$^3$). The ampule was placed in a MTI OTF-1200X-II two-zone tube furnace with the hot zone maintained at 1050 $\degree$C and the cold (growth) zone maintained at 850 $\degree$C for 7 days, before cooling the hot zone to 600 $\degree$C and the cold zone to 500 $\degree$C over 600 minutes and maintained at those respective temperatures for 7 days. The cold and hot zones were then switched, the previous hot zone (new cold zone) was cooled to 400 $\degree$C at a rate of 0.67 $\degree$C/min while the previous cold zone (new hot zone) was maintained at 500 $\degree$C, before both zones were cooled to 25 $\degree$C over the course of 475 minutes.  

\subsection{Single Crystal X-ray Diffraction Measurements}
Single crystal X-ray diffraction (SCXRD) data were collected at approximately 299 K on a Bruker D8 Diffractometer with Mo K$\alpha$ radiation. Data reduction, scaling, and absorption corrections were performed in the commercial APEX5 software. Olex2\cite{dolomanov_olex2_2009} was used to solve the structures by intrinsic phasing using ShelXT\cite{sheldrick_shelxt_2015} and refined to convergence by full-matrix least squares minimization using ShelXL\cite{sheldrick_crystal_2015}. Reconstructed scattering planes were generated from the frames in APEX5.

\subsection{Compositional Characterization}
Energy-dispersive X-ray spectroscopy (EDS) was conducted on a FEI Quanta 3D FEG to determine elemental composition of the samples. An accelerating voltage of 20 kV was used and the sample was affixed to the sample holder using carbon tape. Raman spectroscopy data were collected on a Horiba LabRAM HR Evolution with an ultra-low-frequency filter using 633 nm laser excitation and powers between 1 and 8 mW. Raman spectroscopy data were normalized to the highest intensity peak within the specified window and smoothed with a Savitzky–Golay filter.

\subsection{Physical Property Measurements}
DC magnetization measurements were carried out on a Quantum Design (QD) Physical Property Measurement System (PPMS) Dynacool equipped with a 12 T magnet using the Vibrating Sample Magnetometer (VSM) option. Single crystals were affixed to quartz paddle sample holders with GE Varnish such that the magnetic field was applied perpendicular to the crystallographic $c$-axis or with a VSM powder sample holder in a brass half-tube sample holder such that the magnetic field was applied parallel to the $c$-axis. Heat capacity measurements were carried out on a QD PPMS Dynacool using the Heat Capacity option. Apiezon N grease was used to affix the sample to the stage. Magnetization versus applied field data were interpolated for visualization purposes with further details in the supplementary information (Figure S11).

\subsection{Electron Microscopy}
Cross sections of bulk \ch{Co_{$x$}TaS2} crystals were prepared using a gallium focused ion beam (Thermo Fisher Helios G4/G5 UX FIB). Protective layers of carbon or tungsten and platinum were deposited by both the electron and ion beams, and lamella were milled to be electron-transparent along the [100] and [001] zone axes. Rough milling of the lamella was performed at an ion beam voltage of 30 kV, and final polishing was done at beam voltages of 2 kV and 5 kV. 

Cross-sectional \ch{Co_{$x$}TaS2} samples were imaged along the [100] and [001] zone axes. Selected-area diffraction patterns (SAED), HR-TEM images, and convergent beam electron diffraction patterns (CBED) were obtained in a FEI TitanX 60 - 300 TEM and in a FEI ThemIS 60 - 300 TEM at accelerating voltages of 80 kV (Figure S8 and S10). Low beam voltages and currents were used to prevent sample damage and intercalant movement during imaging. SAED patterns were obtained with a 40 micron diameter selected area aperture. CBED patterns were acquired with a semi-convergence angle of 1.5 mrad.

Atomic-resolution imaging was performed in TEAM 1 aberration-corrected STEM at 80 kV and in a Thermo Fisher Spectra 300 X-CFEG STEM at 120 kV with semi-convergence angles of 24 mrad and 30 mrad, respectively (Figure S7, S9). Probe currents between 30 – 60 pA were used. Annular dark field (ADF) and integrated differential phase contrast (iDPC) images were simultaneously acquired at collection angles of $\sim$20--48 mrad. Smaller collection angles were chosen to increase the signal from the lighter Co intercalants against the heavy \ch{TaS2} background. 

The $\sqrt{3}a\times\sqrt{3}a$ intercalant ordering was identified from superlattice peaks in the diffraction patterns. In the [100] diffraction patterns, superlattice peaks appear at 1/3 and 2/3 fractional spacings between the (0 $k$ 0) parent Bragg reflections, and in the [001] diffraction patterns, a set of superlattice peaks appears at 1/$\sqrt{3}$ of the parent Bragg reflection spacing, rotated $30\degree$ with respect to the host lattice. This is consistent with a $(\sqrt{3}a\times\sqrt{3}a)$ $R30\degree$ Co superlattice. 

Disorder within the $\sqrt{3}a\times\sqrt{3}a$ intercalant superlattice can be identified from atomic-resolution images. In an ordered superlattice, Co intercalants are expected to occupy 2$c$ or 2$d$ Wyckoff sites. When projected along the [100] zone axis, one column of Co atoms appears in the van der Waals interface for every three Ta atoms. When the superlattice is disordered and Co intercalants occupy multiple Wyckoff sites, the [100] zone axis no longer captures single Co atomic columns, but rather a projected mixture of multiple site occupancies, resulting in a ‘smeared’ intensity in the van der Waals interface. Along the [001] zone axis, the disorder is masked, as all potential Co sites whether ordered or disordered coincide with the brighter Ta atomic columns.

\begin{acknowledgement}

We thank P. Garrett Hegel and Lilia S. Xie for helpful discussions. This material is based on work supported by the Quantum Materials (KC2202) program under the U.S. Department of Energy, Office of Science, Office of Basic Energy Sciences, Materials Sciences and Engineering Division, under Contract No. DE-AC02-05CH11231 (synthesis, magnetic measurements). Electron microscopy work (A.R.) was supported by the Science and Technology Center on Real-Time Functional Imaging (STROBE), under NSF award No. DMR-1548924. D.K.B. also acknowledges support from the Heising–Simons Faculty Fellowship and the Philomathia Foundation. Electron microscopy and SCXRD at the Molecular Foundry were also supported by the Office of Science, Office of Basic Energy Sciences, of the U.S. Department of Energy under Contract No. DE-AC02-05CH11231, under user proposal number(s) MFP-8779, MFP-8898, MFP-9279, and MFP-9287. Electron microscopy was also supported by the Platform for the Accelerated Realization, Analysis, and Discovery of Interface Materials (PARADIM) under NSF Cooperative Agreement No. DMR-2039380. This work made use of the Cornell Center for Materials Research (CCMR) Shared Facilities, which are supported through the NSF MRSEC Program (No. DMR-1719875). The Thermo Fisher Spectra 300 X-CFEG was acquired with support from PARADIM (NSF MIP DMR-2039380) and Cornell University.

\end{acknowledgement}

\bibliography{ref}

\end{document}